\documentclass[aps,prl,reprint,superscriptaddress]{revtex4-2}

\usepackage{amsmath}
\usepackage{amssymb}
\usepackage{dsfont}
\usepackage{bm}
\usepackage{graphicx}
\usepackage{mathtools}
\usepackage[
    colorlinks=true,
    citecolor=blue,
    linkcolor=blue,
    urlcolor=blue
]{hyperref}
\DeclareMathOperator{\Tr}{Tr}
\renewcommand{\Re}{\operatorname{Re}}
\renewcommand{\Im}{\operatorname{Im}}
\newcommand{\EE}{\mathbb{E}}
\newcommand{\para}{\uparrow\uparrow}
\newcommand{\anti}{\uparrow\downarrow}

\begin{document}

\title{Collective Measurement Size in Multiparameter Quantum Sensing}

\author{Tariq Aziz}
\email{tariq@ahu.edu.cn}
\affiliation{State Key Laboratory of Opto-Electronic Information
Acquisition and Protection Technology, School of Physics,
Anhui University, Hefei 230601, People's Republic of China}
\affiliation{Department of Physics, Mirpur University of Science and Technology (MUST), Mirpur 10250, AJK, Pakistan}

\author{Augusto Smerzi}
\email{augustosmerzi@sztu.edu.cn}
\affiliation{College of Engineering Physics,
Shenzhen Technology University, Shenzhen 518118, China}

\author{Dong Wang}
\email{dwang@ahu.edu.cn}
\affiliation{State Key Laboratory of Opto-Electronic Information
Acquisition and Protection Technology, School of Physics,
Anhui University, Hefei 230601, People's Republic of China}

\date{\today}

\begin{abstract}
The Holevo bound determines the ultimate precision of
multiparameter quantum sensing, leaving open how many
probes must be measured jointly to approach this precision.
By quantifying commutator fluctuations and the additional
variance from modifying measured observables, we classify
convergence rates for compatible sensors at full rank.
The excess over the Holevo bound decays as the inverse
square root of block size precisely when two noncommuting
linear combinations of optimal single-probe observables
commute with the state. Otherwise, the excess vanishes
or decays inversely with block size.
Consequently, sensors with identical operating states,
quantum Fisher information, and commutator operators
can require quadratically different collective measurement
sizes. For transverse field sensing, pairwise measurements
of sufficiently polarized antiparallel spins yield lower
estimation error than the parallel-spin Holevo bound for
the same total number of spins.
Our results establish a criterion based on single-probe
operators for selecting sensor encodings that reduce
collective measurement requirements without sacrificing
asymptotic precision.
\end{abstract}
\maketitle

\begin{figure}[t]
\includegraphics[width=\columnwidth]{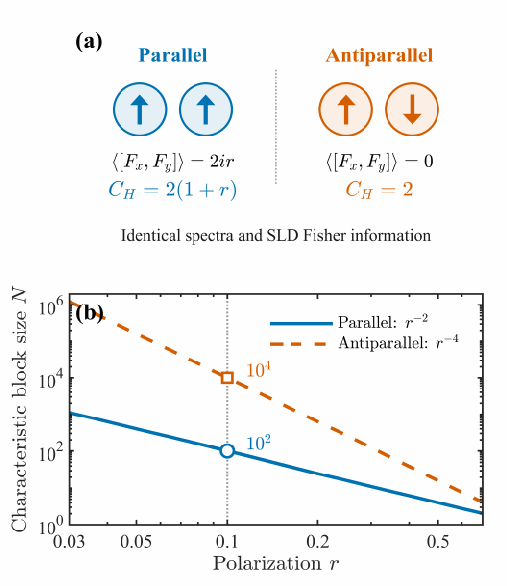}
\caption{Collective measurement sizes near spectral
degeneracy. (a)~Parallel and antiparallel spin
configurations with identical state spectra and SLD
quantum Fisher information. Their mean transverse
commutators are nonzero and zero, respectively.
(b)~Characteristic block sizes for weak polarization.
The parallel-spin crossover occurs at $N\sim r^{-2}$,
while the antiparallel-spin crossover occurs at
$N\sim r^{-4}$. The lines indicate scaling regimes
and do not specify sharp finite-$N$ boundaries.}
\label{fig:scales}
\end{figure}

\textit{Introduction.---}
How many antiparallel spins must be measured together
to beat the parallel-spin precision limit at equal
spin cost?
For two transverse field components, reversing half
the spins [Fig.~\ref{fig:scales}(a)] preserves
the quantum Fisher information
and improves the asymptotic precision~\cite{Miyazaki2022,
Sasmal2026}. We find that a four-outcome projective
measurement on each antiparallel pair suffices above
a threshold polarization. At weak polarization $r$,
beating the parallel limit requires blocks of order
$r^{-2}$ spins, while halving the leading unpolarized
excess requires order $r^{-4}$.

Noncommuting observables limit simultaneous
estimation~\cite{Helstrom1976,Holevo1982,
Braunstein1994,Ragy2016}.
Collective measurements~\cite{MassarPopescu1995,
GillMassar2000} can approach the Holevo
bound~\cite{Holevo1982,HayashiMatsumoto2008,
KahnGuta2009,Yamagata2013,Yang2019,Fujiwara2023}.
Experiments have demonstrated precision gains with
two or three probes~\cite{Hou2018,Conlon2023,
Zhou2025,Yung2026}.

Finite-copy bounds~\cite{Conlon2021,Chen2022,
ChenHierarchy2022,ChenWangYuan2024,HayashiOuyang2023,
Zhang2026} and conditions for attaining the Holevo
bound~\cite{Conlon2022,Li2026,Niu2026} are known.
For blocks of $N$ probes, the normalized Nagaoka--Hayashi
bound approaches the Holevo bound with gap
$O(N^{-1/2})$~\cite{Conlon2022}.
For readouts reproducing prescribed first moments
in every input state,
Chen obtained attainable excess bounds of
$O(N^{-1/3})$ for several observables and $O(N^{-1/2})$
for two. The latter order is optimal for a noncommuting
pair with zero mean commutator at full rank~\cite{Chen2026}.
Wang and Qiu used Gaussian pointers to attain the
compatible limit for phase estimation~\cite{WangQiu2026}.
Related collective constructions appear in
Refs.~\cite{Bagan2006,Len2022,Ning2026,Tsang2026}.
Block-size tradeoffs are also known for tomography
in trace distance~\cite{ChenLiLiu2024,Pelecanos2025,
Keskin2026}.

In this Letter, we classify attainable convergence rates
for compatible finite-dimensional models at full rank.
For two noncommuting optimal observables, varying the
first-moment operators under local unbiasedness improves
the excess from order $N^{-1/2}$ to $N^{-1}$ whenever
at least one observable fails to commute with the state.
For optimal observables fixed up to centering, we derive
the leading excess error near spectral degeneracy.
Our results provide a criterion for reducing collective
measurement size through the sensor encoding without
sacrificing asymptotic precision.

\textit{Precision for a finite measurement block.---}
Let $\rho_{\bm\theta}$ be a differentiable family of
full-rank states on $\mathbb C^d$ with $m$ independent
derivatives $\partial_j\rho$ at the operating state $\rho$,
where $\partial_j=\partial/\partial\theta_j$. A measurement $\mathcal E$ on $N$ identical
probes has classical Fisher information matrix
$I_N(\mathcal E)$. For positive-definite weight
$G$, define (excluding singular $I_N$)
\begin{equation}
R_N=N\inf_{\mathcal E}\Tr[GI_N(\mathcal E)^{-1}],
\qquad
\Delta_N=R_N-C_H,
\label{eq:risk}
\end{equation}
where $C_H$ is the Holevo bound.
At the known operating point, $R_N/N$ is the minimum
weighted variance among locally unbiased estimators.
It also determines the asymptotic precision obtained
by repeating the measurement on independent blocks.
The excess $\Delta_N$ is nonnegative and tends to
zero as $N\to\infty$~\cite{Yamagata2013,
Yang2019,Fujiwara2023}.

A linear change of parameters sets $G=I_m$.
The symmetric logarithmic derivatives (SLDs)
satisfy $\partial_j\rho=(\rho L_j+L_j\rho)/2$.
Write $J_{jk}=\Re\Tr(\rho L_jL_k)$ for the SLD
quantum Fisher information matrix and
$X_j=\sum_k(J^{-1})_{jk}L_k$ for the observables
dual to the SLDs.
They satisfy $\Tr(X_j\partial_k\rho)=\delta_{jk}$.
When $\Tr(\rho[X_j,X_k])=0$ for every pair,
the parameters are asymptotically compatible and
$C_H=\Tr(J^{-1})$~\cite{Ragy2016}.

For a single-probe operator $A$, with $A^{(\nu)}$
acting on probe $\nu$, define its normalized fluctuation
$F_A=N^{-1/2}\sum_{\nu=1}^N
[A^{(\nu)}-\Tr(\rho A)I]$, where $I$ is the identity. Then
\begin{equation}
[F_A,F_D]=\Tr(\rho[A,D])
+N^{-1/2}F_{[A,D]}.
\label{eq:comm}
\end{equation}
Compatibility cancels the first term for
$A=X_j$ and $D=X_k$.

\textit{Convergence at full-rank states.---}
Let $\mathcal C_\rho=\{X\in\operatorname{span}_{\mathbb R}
(X_1,\ldots,X_m):[X,\rho]=0\}$.

\textit{Theorem 1.}
At any fixed full-rank operating state of an
asymptotically compatible model,
\begin{equation}
\Delta_N=
\begin{cases}
0, & [X_j,X_k]=0\quad\forall j,k,\\
\Theta(N^{-1/2}), & \mathcal C_\rho\text{ noncommutative},\\
\Theta(N^{-1}), & \text{otherwise}.
\end{cases}
\label{eq:rates}
\end{equation}
Here $\Theta$ denotes matching upper and lower orders.
The zero branch follows from finite-copy
attainability~\cite{Conlon2022}.
A noncommutative subspace contains a noncommuting pair.
Define $B_j=-i[\rho,X_j]$ and $Q_{jk}=\Tr(B_jB_k)$.
The kernel of $Q$ gives the coefficient vectors of
observables in $\mathcal C_\rho$.
At a nondegenerate state, the excess is zero or
$\Theta(N^{-1})$.

By Naimark's theorem, use commuting readouts $T_j$
and an isometry $V$, with $\EE T_j=0$ and normalized
responses $\partial_k\EE T_j/\sqrt N=\delta_{jk}$,
where $\EE$ denotes expectation.
Set $P=\sqrt{\rho^{\otimes N}}$, $F_j=F_{X_j}$,
$H_j=V^\dagger T_jV=F_j+h_j$, and $E_j=T_jV-VH_j$.
Local unbiasedness gives
\begin{equation}
R-C_H=\sum_j
\left(\|h_jP\|_2^2+\|E_jP\|_2^2\right),
\label{eq:identity}
\end{equation}
where $R=\sum_j\|T_jVP\|_2^2$ and
$\|A\|_2^2=\Tr(A^\dagger A)$.
If $h_j=0$ for all $j$, the readouts reproduce the means of
$F_j$ in every block state. For any noncommuting pair,
Nagaoka's inequality~\cite{Nagaoka2005} then gives
$R-C_H\geq\|PF_KP\|_1/\sqrt N$, where
$K=-i[X_1,X_2]$ and $\|\cdot\|_1$ is the trace norm.
At full rank the numerator is bounded away from
zero~\cite{Chen2026} (Appendix A).
Local unbiasedness permits nonzero $h_j$ that reduce
joint measurement noise at quadratic cost.
For the upper bounds, successive oscillator interactions
resolve directions outside $\mathcal C_\rho$ with
root-mean-square error $O(N^{-1/2})$.
The remaining observables can be measured jointly
if commuting, or through weak measurements with
error $O(N^{-1/4})$ otherwise (Appendix A).

Let $\Delta_{\leq n}$ denote the minimum excess
when measurements act on at most $n$ probes at a time.
The minimum block size $m_\delta$ satisfying
$\Delta_{\leq m_\delta}/C_H\leq\delta$
at fixed $\rho$ is respectively $1$, $\Theta(\delta^{-2})$,
or $\Theta(\delta^{-1})$, as $\delta\to0$.
These orders also hold for unequal blocks and classical
feedback without quantum memory between blocks
(Appendix E).

\textit{Weak spectral splitting.---}
Consider a known control parameter $r\geq0$
that changes the state at the estimation point
according to $\rho_r=\rho_0+rB+O(r^2)$, with
$\rho_0>0$ and $[B,\rho_0]=0$.
We assume that the SLD-dual observables satisfy
$X_j=W_j-\Tr(\rho_rW_j)I$, where the fixed
Hermitian operators $W_j$ commute with $\rho_0$.
The parameters are compatible for all sufficiently
small $r$, namely
$\Tr(\rho_r[W_j,W_k])=0$.

Define
$K_{jk}=-i[W_j,W_k]$ and
$v_j=i\rho_0^{-1}[W_j,B]$.
The operator $K_{jk}$ determines the commutator
fluctuation in Eq.~\eqref{eq:comm}.
The operator $v_j$ describes the first-order
response of the perturbed state to a rotation
generated by $W_j$.
We use the real inner product
$\langle A,D\rangle_0=\Re\Tr(\rho_0AD)$ and
write $L=\sum_j\langle v_j,v_j\rangle_0$.

\textit{Theorem 2(a).}
For two parameters, let
$K=K_{12}$ and $\sigma^2=\Tr(\rho_0K^2)$.
If $\sigma^2>0$ and $L>0$, there exist
positive constants $a,b,r_0,N_0$, independent
of $N$ and $r$, such that
\begin{equation}
\frac{a}{\sqrt N+Nr^2}
\leq\Delta_N(r)\leq
\frac{b}{\sqrt N+Nr^2}
\label{eq:uniform}
\end{equation}
for $0\leq r\leq r_0$ and $N\geq N_0$.

At degeneracy, the excess decreases as $N^{-1/2}$.
For $Nr^4\gg1$, it is of order $1/(Nr^2)$.
The crossover occurs at $N\sim r^{-4}$
[Fig.~\ref{fig:scales}(b)].

Theorem~2(a) permits residual spectral degeneracy.
If $B$ has a nondegenerate spectrum within each
eigenspace of $\rho_0$, every noncommuting pair
satisfying the assumptions has $L>0$.
For more parameters, the effect of residual
degeneracy depends on which linear combinations
of the $W_j$ commute with $B$.

\textit{Attaining the uniform bound.---}
The lower bound follows from the commutator
inequality in Appendix A.
For an initially centered Gaussian oscillator with
dimensionless quadratures $[q,p]=i$, set
$\epsilon=N^{-1/4}$.
For $r\leq\epsilon$, apply $e^{-iF_2p/\epsilon}$
and measure $\epsilon q$ and $F_1$.
The noise and disturbance are $O(\epsilon)$
in root-mean-square norm.

For $r\geq\epsilon$, an orthogonal change of parameter
coordinates gives a bounded Hermitian $A$ with
$[A,\rho_0]=0$ and
$-i\Tr(\rho_r[W_j,A])=r\delta_{j2}$.
Apply $U=e^{-iF_2p}e^{iF_Aq/r}$ and measure $q$ and $F_1$.
The first interaction shifts $F_2$ by $-q$ to leading
order, canceling the initial oscillator position
in the final readout.
Both errors are $O(1/(r\sqrt N))$ (Appendix A).
Related collective light--atom interactions have
been developed in Refs.~\cite{Guta2008,Julsgaard2001,
Muschik2006,Hammerer2010,Tsang2026}.

\textit{Exact crossover for several parameters.---}
We next determine the leading excess throughout
the crossover for any fixed number $m$ of
compatible parameters.

Let $A_1,\ldots,A_s$ be an orthonormal basis,
with respect to $\langle\cdot,\cdot\rangle_0$,
of the real span of the operators $K_{jk}$ and
$v_j$. Write $\bm u_j$ for the coordinate vector
of $v_j$ in this basis and define
$Y_{jk}(\bm z)=\sum_a
\langle K_{jk},A_a\rangle_0z_a$.
A standard Gaussian vector $\bm z\in\mathbb R^s$
describes the joint limiting fluctuations of $A_a$;
$\EE_{\bm z}$ denotes expectation over this vector.
Their mean commutators vanish at $r=0$
because each $A_a$ commutes with
$\rho_0$~\cite{Goderis1989}.

Introduce an auxiliary variable
$\bm p\in\mathbb R^m$ and the linear map
$M\bm p=\sum_jp_j\bm u_j$.
For $t\geq0$, define
$D_j=\partial_{p_j}+t\bm u_j\cdot\nabla_{\bm z}$
and
\begin{equation}
b_j=\sum_kp_k\int_0^1(1-x)
Y_{jk}(\bm z-xtM\bm p)\,dx.
\label{eq:potential}
\end{equation}
The differential operators
$\mathcal D_j=iD_j+b_j$ satisfy
$[\mathcal D_j,\mathcal D_k]=-iY_{jk}(\bm z)$.
This identity follows from the Jacobi identity
for the $W_j$.

\textit{Theorem 2(b).}
Under the weak-splitting assumptions,
for any fixed $m$ and $rN^{1/4}\to t<\infty$,
\begin{equation}
\lim_{N\to\infty}\sqrt N\,\Delta_N(r)
=\inf_\psi\EE_{\bm z}\int d\bm p
\sum_j\|\mathcal D_j\psi\|^2
\equiv\mathcal F(t).
\label{eq:general}
\end{equation}
The infimum is over smooth complex
vector-valued functions of $(\bm p,\bm z)$
with Euclidean norm $\|\cdot\|$,
with arbitrary finite vector dimension,
compact support in $\bm p$, and independent
of $\bm z$ outside a compact set, satisfying
$\int\|\psi(\bm p,\bm z)\|^2d\bm p=1$
for every $\bm z$.
Limits in the quadratic form in
Eq.~\eqref{eq:general} are permitted.

Equation~\eqref{eq:general} has the form of a
kinetic energy in a magnetic field.
The field components are the fluctuating
commutators $Y_{jk}$.
The derivatives along $\bm u_j$ describe
the changes of these fluctuations produced
by the weak spectral splitting.
The normalization at each $\bm z$ expresses
preservation of the probe probability
distribution.

To obtain the upper bound, introduce an
auxiliary system with momentum coordinates
$\bm p$ and apply the collective interaction
$\exp(-i\sum_jp_jF_j/\epsilon)$, with
$\epsilon=N^{-1/4}$.
A preliminary interaction prepares its
amplitude as a function of the probe
fluctuations $F_{A_a}$.
Measurement of the commuting positions
$i\epsilon\partial_{p_j}$ gives the error
functional in Eq.~\eqref{eq:general}.

For the converse, define $\mathcal Q_jX=T_jX-XF_j$
for operators $X$ mapping the probe space into the
dilation space.
At every $N$,
$[\mathcal Q_j,\mathcal Q_k]X
=-iN^{-1/2}XF_{K_{jk}}$.
For near-optimal readouts,
$\sqrt N\sum_j\|\mathcal Q_j(VP)\|_2^2$ equals
$\sqrt N(R-C_H)$ plus $t^2L/4+o(1)$ because $P$ need
not commute with $F_j$. Gaussian localization gives
amplitudes whose squared norms converge to a translated
Gaussian density. Their norm derivatives contribute
at least $t^2L/4$ in the limit of vanishing localization
width. Separating this energy gives the converse (Appendix B).

\textit{Which incompatibilities persist?---}
At $t=0$, the field is constant as a function
of $\bm p$ for each realization of $\bm z$.
An orthogonal transformation reduces the
antisymmetric matrix $Y$ to independent
two-dimensional blocks. Their minimum
energies give $\mathcal F(0)=\EE\Tr|Y|/2$,
where $|Y|=\sqrt{Y^TY}$.
For two parameters, this coefficient agrees
with the fixed-observable result of
Ref.~\cite{Chen2026}.

A weak splitting acts differently on the
various parameter combinations.
Let $\mathcal N=\ker M$ and let $\Pi$ denote
the orthogonal projection onto $\mathcal N$.
A vector $\bm a$ belongs to $\mathcal N$
precisely when $\sum_ja_jW_j$ commutes with
$B$.

\textit{Theorem 3.}
The part of the leading excess that persists
as $t\to\infty$ is
\begin{equation}
\lim_{t\to\infty}\mathcal F(t)
=\frac12\EE\Tr|\Pi Y\Pi|.
\label{eq:residual}
\end{equation}
If the observables corresponding to
$\mathcal N$ commute with one another, then
$\mathcal F(t)=\kappa/t^2+o(t^{-2})$.
The coefficient is
\begin{equation}
\kappa=\min_{\bm a}\EE|\bm a(\bm z)|^2,
\quad
d_ja_k-d_ka_j=-Y_{jk},
\label{eq:coefficient}
\end{equation}
where $d_j=\bm u_j\cdot\nabla_{\bm z}$ and $\bm a$
ranges over real centered quadratic vector fields.

The coefficient therefore follows from a
finite-dimensional least-squares problem
involving single-probe operators.
For two parameters with $L>0$, the space
$\mathcal N$ has dimension at most one.
The residual term in Eq.~\eqref{eq:residual}
then vanishes, in agreement with Theorem~2(a).
For several parameters, the coefficient of
$N^{-1/2}$ can remain nonzero in the ordered
limit of Eq.~\eqref{eq:residual}.
This occurs precisely when two linear
combinations of the optimal observables
commute with $B$ and fail to commute with
each other. Higher-order spectral splittings
may change the convergence at larger block sizes.

\textit{Closed form for two parameters.---}
For a compatible pair satisfying the hypotheses
of Theorem~2(a), let $c_j=\langle v_j,K\rangle_0$
and $\Gamma_{jk}=\langle v_j,v_k\rangle_0$.
Equation~\eqref{eq:coefficient} gives
$\kappa=[\sigma^2-
\bm c^T(LI_2+\Gamma)^{-1}\bm c]/L$.
For a planar qubit~\cite{Bagan2006,Len2022}
with Bloch vector $(\theta_2,0,r+\theta_1)$ at
$\bm\theta=0$, the optimal observables are Pauli matrices
$W_1=\sigma_z$ and $W_2=\sigma_x$. Here $\sigma^2=L=4$,
$\bm c=(0,4)^T$ and $\kappa=1/2$.
For this model, Theorem~1 determines the convergence
rates left open by the finite-copy calculations of
Ref.~\cite{Zhang2026}: $N^{-1/2}$ at $r=0$ and
$N^{-1}$ at fixed $0<r<1$, with an $r^{-4}$
crossover from Theorem~2.

When $c_1=c_2=0$, the commutator fluctuation
is unchanged along both directions $d_j$.
Writing $Z=Y_{12}(\bm z)$, with
$\EE Z^2=\sigma^2$, the minimization in
Eq.~\eqref{eq:general} reduces to
\begin{equation}
\mathcal F(t)=
\sup_{|s|\leq1}
\EE\left[Zs(Z)-\frac{t^2L}{4}s(Z)^2\right].
\label{eq:scalar}
\end{equation}
The supremum is over measurable functions
$s:\mathbb R\to[-1,1]$.
For $t>0$, the maximizer is
$s(Z)=\max(-1,\min(1,2Z/(t^2L)))$.
Gaussian integration gives
\begin{equation}
\mathcal F(t)=
\sigma H\left(\frac{t^2L}{2\sigma}\right),
\label{eq:crossover}
\end{equation}
where
\begin{equation}
H(u)=\frac{\mathrm{erf}(u/\sqrt2)}{2u}
+\phi(u)-u\overline{\Phi}(u).
\label{eq:H}
\end{equation}
Here $\phi$ and $\overline{\Phi}$ are the
standard normal density and upper-tail
probability, respectively.
The limiting values are
$H(0)=\sqrt{2/\pi}$ and
$H(u)\sim1/(2u)$ as $u\to\infty$.

As in Ref.~\cite{Chen2026}, the conditional measurement
first estimates the commutator fluctuation to determine
the measurement noise. Here the outcome also determines
the modifications to the first-moment operators.
At small $t$, reducing the commutator fluctuation is
costly. At large $t$, the optimal corrections cancel
it to leading order.

\textit{Parallel and antiparallel spins.---}
Consider spin-$1/2$ particles initially polarized
along the longitudinal axis.
A weak transverse magnetic field rotates their
Bloch vectors.
For a known polarization $r>0$, the resulting
transverse displacements are proportional to
$r$ times the rotation angles.
This change of coordinates leaves the relative
excess error $\Delta_N/C_H$ unchanged.

We use displacement coordinates $(x,y)$,
which remain regular at $r=0$.
To first order about $x=y=0$, parallel spins have
Bloch vector $(x,y,r)$, and antiparallel ensembles
contain equal numbers with $(x,y,r)$ and $(-x,-y,-r)$.
Parallel and antiparallel configurations have
been studied in direction
estimation~\cite{Gisin1999,Massar2000,
Chang2014,Tang2020},
joint measurability~\cite{Patra2026},
and compatible multiparameter
estimation~\cite{Miyazaki2022,Sasmal2026}.
Joint measurability of single-spin observables
does not imply attainment of the
multiparameter SLD bound~\cite{Sasmal2026}.
We determine the leading excess of the
attainable estimation error over the Holevo bound.

Here $N$ counts spins in Eq.~\eqref{eq:risk};
$\para$ and $\anti$ label the two preparations.
Both preparations have the identity SLD Fisher
information matrix per spin.
For parallel spins, the optimal observables
$\sigma_x,\sigma_y$ have mean commutator
$2ir$, giving $C_H^{\para}=2(1+r)$.
For antiparallel spins the mean commutators
cancel, giving $C_H^{\anti}=2$.

\textit{When does one pair suffice?---}
For every $0\leq r<1$, the minimum normalized error
for one antiparallel pair is
\begin{equation}
R_2^{\anti}=\frac{9-r^2}{3+r^2}.
\label{eq:pair}
\end{equation}
This is below $C_H^{\para}$ precisely for $r>r_c$,
where $2r_c^3+3r_c^2+6r_c=3$ and $r_c\simeq0.399145$.
Individual spin measurements have normalized cost at
least $4$~\cite{GillMassar2000}.

To prove Eq.~\eqref{eq:pair}, rotate the second spin by
$\pi$ about $z$ to give both spins the same transverse
displacements. Put $p_{1,2}=(1\pm r)/2$,
$|e_1\rangle=|01\rangle$, $|e_2\rangle=|10\rangle$.
Write $\rho$ for the rotated pair state.
For outcomes $z=\hat x+i\hat y$ of a measurement
$E(dz)$, let $T=\int zE(dz)$, $D=\int|z|^2E(dz)$ and
$w_i=(\langle00|T|e_i\rangle+\langle e_i|T|11\rangle)/2$.
Local unbiasedness gives
$2=\Tr[T(\partial_x-i\partial_y)\rho]=2\sum_i p_iw_i$.
By Naimark dilation, $D\geq TT^\dagger$ and $D\geq T^\dagger T$.
Use the first bound on $|00\rangle$, the second on
$|11\rangle$, and their average on $|e_i\rangle$.
Since $\rho$ has diagonal $(p_1p_2,p_1^2,p_2^2,p_1p_2)$,
$2\Tr(\rho D)\geq2\sum_i p_i(2-p_i)|w_i|^2$.
Minimization gives Eq.~\eqref{eq:pair} at
$w_{1,2}=(3\pm r)/(3+r^2)$.

Write $|w\rangle=\sum_iw_i|e_i\rangle$,
$s=\|w\|$ and $\omega=e^{2\pi i/3}$.
Project onto the three orthonormal vectors
$(|00\rangle+\omega^k|w\rangle/s+\omega^{2k}|11\rangle)/\sqrt3$,
$k=0,1,2$, and their orthogonal complement.
Report $s\omega^k$ and zero, respectively.
The resulting first moment is
$T=|00\rangle\langle w|+|w\rangle\langle11|
+s|11\rangle\langle00|$.
The last term has zero mean and zero first derivatives.
The readout is locally unbiased and $D=TT^\dagger$
gives equality.
Reproducing the two prescribed transverse spin
averages on every input requires $w_1=w_2=1$, giving error at
least $3-r^2$. For $r_c<r\leq\sqrt2-1$, a pair can
beat $C_H^{\para}$ only if the first moments are allowed
to depart from those averages.

\textit{Weak polarization.---}
The two crossovers are
\begin{equation}
\begin{aligned}
\lim_{\substack{N\to\infty\\r=h/\sqrt N}}
\sqrt N\,\Delta_N^{\para}
&=2(\EE|Z_0+h|-h),\\
\lim_{\substack{N\to\infty\\r=t/N^{1/4}}}
\sqrt N\,\Delta_N^{\anti}
&=2H(2t^2),
\end{aligned}
\label{eq:spins}
\end{equation}
where $Z_0$ is standard normal, $h,t\geq0$ are fixed,
and $N$ is even for antiparallel spins.

For parallel spins, the mean and fluctuating
parts of the commutator become comparable
when $r\sqrt N$ is of order unity
[Fig.~\ref{fig:scales}(b)].
The crossover function in the first line of
Eq.~\eqref{eq:spins} was derived for fixed first
moments in Theorem~S4 of Ref.~\cite{Chen2026}.
Our matching lower bound (Appendix D) establishes
its optimality over all locally unbiased estimators.

\begin{figure}[t]
\includegraphics[width=\columnwidth]{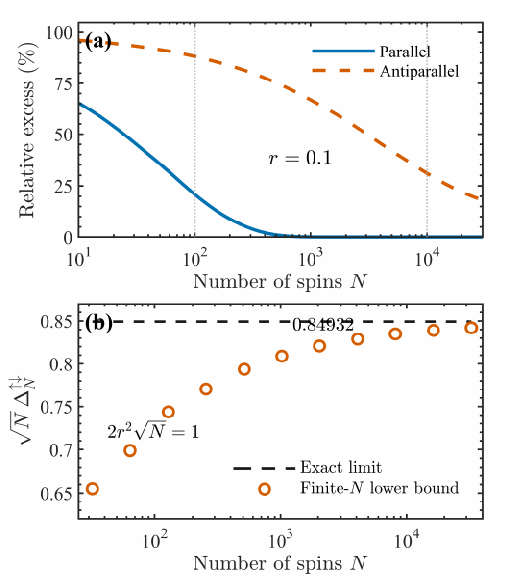}
\caption{Effect of reversing half the spins.
(a)~Excess error relative to its leading
unpolarized value, evaluated from
Eq.~\eqref{eq:spins} at $r=0.1$.
At $N=400$, the leading expressions predict
approximately $2\%$ for parallel spins and
$78\%$ for antiparallel spins.
(b)~Scaled excess error for antiparallel spins
along $2r^2\sqrt N=1$.
Symbols give the finite-block lower bounds
of Eq.~\eqref{eq:A_finite}.
The horizontal line gives the limiting value
$2H(1)=0.84932$.}
\label{fig:crossover}
\end{figure}

For antiparallel spins, use spin pairs $(A,B)$ as probes
with coordinates $\sqrt2(x,y)$.
The observables
$W_j=(\sigma_j^A-\sigma_j^B)/\sqrt2$,
$j=x,y$, give $K=\sigma_z^A+\sigma_z^B$,
$\sigma^2=2$, $L=8$, and $c_1=c_2=0$.
Equation~\eqref{eq:crossover} applied to
$N/2$ pairs gives the second line of
Eq.~\eqref{eq:spins}. Figure~\ref{fig:crossover}(a)
compares the leading excesses, and panel (b) compares
the antiparallel limit with finite-block lower bounds.

Let $N_*(r)$ be the smallest even block size with
$R_N^{\anti}<C_H^{\para}$.
As $r\to0$ with $Nr^2\to x>0$, Eq.~\eqref{eq:spins} gives
$(R_N^{\anti}-2)/(2r)\to\sqrt{2/(\pi x)}$.
The uniform lower bound in Eq.~\eqref{eq:lower}
excludes $Nr^2\to0$. Hence $N_*(r)\sim2/(\pi r^2)$.

A different scale determines how quickly each
preparation approaches its own limit.
Halving the leading unpolarized excess
$2\sqrt{2/(\pi N)}$ requires
$N_{1/2}^{\para}\sim0.24462r^{-2}$ or
$N_{1/2}^{\anti}\sim0.30456r^{-4}$.
At the latter size, the relative excess is already
$\Delta_N^{\anti}/2\sim0.723r^2$.
At fixed $0<r<1$ and even $N$, the parallel excess
is exponentially small by Eq.~(S122) of
Ref.~\cite{Chen2026}, while Theorem~1 gives
$\Delta_N^{\anti}=\Theta(N^{-1})$.
For antiparallel readouts with $h_j=0$, $K$ commutes
with the pair state. The trace-norm bound following
Eq.~\eqref{eq:identity} then gives excess at least
$2\sqrt{2(1-r^2)/(\pi N)}+o(N^{-1/2})$ by the
central limit theorem.

\textit{Measurement size at fixed sensitivity.---}
For fixed first moments, commutator fluctuations can
change the prefactor of the block-size
scaling~\cite{Chen2026}.
We vary signal couplings at fixed asymptotic precision.
Consider pairs with Bloch vectors
$(\theta_1\cos\alpha,\theta_2\sin\alpha,r)$
and
$(-\theta_1\sin\alpha,-\theta_2\cos\alpha,-r)$,
where $0<\alpha\leq\pi/4$ specifies the
relative coupling to each signal.
At $\bm\theta=0$, every member of the family
has the same state, $J=I_2$, and $C_H=2$
per pair.

Writing $g=\sin(2\alpha)$, we obtain
$K=g(\sigma_z^A+\sigma_z^B)$,
$\sigma^2=2g^2$, $L=8$, and $c_1=c_2=0$.
For a block containing $N$ spins,
Eq.~\eqref{eq:crossover} gives
$\sqrt N\,\Delta_{N/2}\to2gH(2t^2/g)$
at $r=tN^{-1/4}$.

Let $m_\delta$ be the smallest maximum number
of spins measured together that permits a
relative excess at most $\delta$.
Allow arbitrary block sizes consisting of
complete pairs and classical feedback between
blocks, with no quantum memory retained between
successive measurements.
For fixed $g>0$, as $\delta\to0$ with
$r^2/\delta$ fixed,
\begin{equation}
m_\delta\sim\frac{g^2H(u)^2}{\delta^2},
\qquad
\frac{u}{H(u)}=\frac{2r^2}{\delta}.
\label{eq:resource}
\end{equation}
For $r^2/\delta\to0$, this gives $2g^2/(\pi\delta^2)$
spins, in agreement with the fixed-observable result
of Ref.~\cite{Chen2026}, Eqs.~(S93) and (S94), after
conversion from pairs to spins. Appendix E derives
Eq.~\eqref{eq:resource} for local estimation with feedback.

For antiparallel spins, $g=1$.
Equation~\eqref{eq:resource} gives leading
estimates for a relative excess of $1\%$ of
approximately $6400$ spins in the limit
$r^2/\delta\to0$ and $2000$ spins at $r=0.1$.
For field sensing, the former limit is taken
at nonzero polarization because the state
at $r=0$ has no field sensitivity.
Changing the relative signal couplings reduces
the required block size by the factor $g^2$
at the same asymptotic sensitivity.

\textit{Identical commutators, different convergence rates.---}
At $\rho_r=I_A\otimes(I_B+r\sigma_z^B)/4$, compare
$\bm W^{(1)}=(\sigma_x^A,\sigma_y^A,\sqrt2\,\sigma_x^B)$
and $\bm W^{(2)}=(\sigma_x^A\sigma_x^B,
\sigma_y^A\sigma_x^B,\sqrt2\,\sigma_z^A\sigma_z^B)$,
with implicit identities.
Set $L_j=W_j$ for $j=1,2$ and $L_3=W_3/2$.
Both models have $J^{-1}=\operatorname{diag}(1,1,2)$,
$C_H=4$, $K_{12}=2\sigma_z^A$, $K_{13}=K_{23}=0$,
and $L=8$. Their response Gram matrices
$(\langle v_j,v_k\rangle_0)_{jk}$ are
$\operatorname{diag}(0,0,8)$ and
$\operatorname{diag}(4,4,0)$, respectively.
The corresponding matrices $Q$ are
$\operatorname{diag}(0,0,2r^2)$ and
$\operatorname{diag}(r^2,r^2,0)$.

In model 1 the first two signals act on the maximally
mixed spin $A$. In model 2 a controlled-NOT from
$A$ to $B$ transforms the state to
$(I+r\sigma_z^A\sigma_z^B)/4$ and the observables to
$(\sigma_x^A,\sigma_y^A,\sqrt2\,\sigma_z^B)$.
Measuring $\sigma_z^B$ reveals the sign of the polarization
of $A$ and preserves the state and its first derivatives.
In both models $F_3$ attains its SLD variance $2$
with zero response to the first two signals.
A readout commuting with $F_3$ and having normalized
response $b$ to signal 3 has covariance $2b$ with $F_3$.
Subtracting $bF_3$ cancels that response without
increasing variance.

The excess therefore reduces to the first two
parameters, giving $\mathcal F_1(t)=2H(0)$ and
$\mathcal F_2(t)=2H(2t^2)$.
At fixed $0<r<1$, only model 1 has a noncommuting
pair in $\mathcal C_\rho$. By Theorem~1,
$\Delta_N^{(1)}=\Theta(N^{-1/2})$ and
$\Delta_N^{(2)}=\Theta(N^{-1})$. Hence
$m_\delta^{(1)}=\Theta(\delta^{-2})$ and
$m_\delta^{(2)}=\Theta(\delta^{-1})$ in two-qubit probes,
although all commutator operators coincide.

\textit{Discussion.---}
For antiparallel spins, randomly rotating the readout by $0$ or $\pi/2$ about $z$ with equal
probability and recording the setting makes the
Fisher matrix isotropic without changing its trace.
The optimal normalized error for these data is
$4N/\Tr I_N$ in displacement coordinates.
An antiparallel block beats the ideal parallel limit
if $\Tr I_N/N>2/(1+r)$.

Suppose each block survives independently with
signal-independent probability $\eta_N$.
A lost block returns only an erasure flag.
With optimal readout of surviving blocks, the
normalized error per attempted spin is
$R_N^{\anti}/\eta_N$.
At $r=0.8$, Eq.~\eqref{eq:pair} gives $2.297$
against $3.6$ for the parallel limit.
The advantage survives for $\eta_2>0.638$.

For independent spin transmission $e^{-\lambda}$
with incomplete blocks discarded, $\eta_N=e^{-\lambda N}$.
The threshold $\lambda_c$ for beating the lossless
parallel limit is the supremum
over even $N$ of $N^{-1}\log(C_H^{\para}/R_N^{\anti})$.
For $Nr^2\to x>0$, dividing this expression by $r^3$
gives $(1-\sqrt{2/(\pi x)})/x$ in the limit.
Equation~\eqref{eq:lower} excludes $x\to0$, and
$R_N^{\anti}\geq2$ excludes $x\to\infty$ at the optimum.
As $r\to0$, maximization gives $\lambda_c\sim2\pi r^3/27$
at $N\sim9/(2\pi r^2)$.
Our results establish convergence rates as an independent
sensor-design criterion: encodings of equal asymptotic
precision can require quadratically different collective
measurement sizes.

\newif\ifreftitles
\reftitlestrue
\newcommand{\ttl}[1]{\ifreftitles #1, \fi}

\clearpage
\onecolumngrid
\begin{center}
\textbf{End Matter}
\end{center}
\twocolumngrid

\setcounter{equation}{0}
\renewcommand{\theequation}{A\arabic{equation}}
\renewcommand{\theHequation}{A\arabic{equation}}

\textit{Appendix A: Convergence rates and uniform bounds.---}
Write $\rho_N=\rho^{\otimes N}$, $S=\sqrt{\rho}$,
$P=\sqrt{\rho_N}$, with $\rho=\rho_r$ for weak splitting.
Centered fluctuations have bounded fixed moments,
since each contributing probe index occurs at least twice.

Choose a noncommuting pair of orthonormal parameter
directions, $K=-i[X_1,X_2]$, $Y=F_K$,
$\beta=\max_{j=1,2}\|[\rho,X_j]\|_1$.
Compatibility gives $\Tr(\rho K)=0$.
Since $E_1^\dagger E_2-E_2^\dagger E_1=-[H_1,H_2]$,
Cauchy--Schwarz and Eq.~\eqref{eq:identity} give
$R-C_H\geq\sum_{j=1}^2\|h_jP\|_2^2-i\Tr(PsP[H_1,H_2])$,
with $s=\alpha\sin(\tau Y)/2$, $0\leq\alpha\leq1$.
The term in $[h_1,h_2]$ costs at most half the squared
norms. Tensor insertion gives $\Tr(PYPY)=\Tr(SKSK)>0$.
Bounded sixth moments give
$\Tr(P\sin(\tau Y)PY)=\tau\Tr(SKSK)+O(\tau^3)$,
hence $\Tr(PsPY)\geq c_0\alpha$ for fixed small $\tau$.
Also $\|[F_j,P]\|_2=\|[X_j,S]\|_2=O(\beta)$.
Jacobi gives $\|[\rho,K]\|_1=O(\beta)$; $e^{iuY}$ at
fixed $u$ changes $F_j$ by a centered $O_2(N^{-1/2})$
term and mean $O(\beta)$ (rotate $\rho$ in the trace).
Here $O_2,o_2$ denote state-weighted root-mean-square orders.
Hence $\|[F_j,\sin(\tau Y)]P\|_2=O(\beta+N^{-1/2})$.
The product rule on $[F_j,PsP]$ bounds linear terms by
$C\alpha(\beta+N^{-1/2})\sum_j\|h_jP\|_2$.
Minimization gives $\Delta_N\geq c_0\alpha/\sqrt N
-C_0\alpha^2(\beta+N^{-1/2})^2$.
Choosing $\alpha=\alpha_0/(1+\sqrt N\beta^2)$ with
small fixed $\alpha_0>0$ proves
\begin{equation}
\Delta_N\geq c/(\sqrt N+N\beta^2).
\label{eq:lower}
\end{equation}
For weak splitting $\beta=O(r)$ with uniform constants
by full rank and positive pairing at $r=0$.

For the upper bounds, let $G=e^{iuF_D}$, where $u$
commutes with the probes, and
$\omega(X,D)=-i\Tr(\rho[X,D])$, $\beta_D=\|[\rho,D]\|_1$.
Use $\|A\|_{k,\zeta}^k=\Tr(\zeta|A|^k)$ in joint state
$\zeta$. For $X(u)=e^{-iuD/\sqrt N}Xe^{iuD/\sqrt N}$,
$G^\dagger F_XG=F_{X(u)}+\sqrt N\Tr[\rho(X(u)-X)]$.
The centered change has coefficients $O(|u|/\sqrt N)$
in a fixed matrix basis; the second-order mean remainder
is $O(\beta_Du^2/\sqrt N)$ by differentiating $\rho$.
Bounded fourth probe moments and Cauchy--Schwarz give
\begin{equation}
G^\dagger F_XG=F_X-u\omega(X,D)+
O_2\!\left(\frac{\|u\|_4+\beta_D\|u\|_4^2}{\sqrt N}\right),
\label{eq:disturbance}
\end{equation}
where $\|u\|_4=\|u\|_{4,\zeta}$.
If $\beta_Du$ has bounded fixed moments, the rotated
probe words expand as $g(u)W$ with fixed words $W$
and coefficients built from bounded functions and
$O(\beta_D|u|)$. Since $[g(u),W]=0$,
$\|g(u)W\|_{2,\zeta}\leq\|g(u)\|_{4,\zeta}\|W\|_{4,\zeta}$.
Induction preserves probe moments without independence.

For bounded $A$ with $\omega(X_j,A)=\nu\delta_{ja}$,
$0<\nu\leq1$, and $\beta_A,\beta_{X_a}=O(\nu)$, use
$U_a=e^{-iF_ap}e^{iF_Aq/\nu}$ with a fresh Gaussian
oscillator. The first interaction shifts $F_a$ by
$-q+O_2(1/(\nu\sqrt N))$ and transforms $p$ exactly
to $p+F_A/\nu$, whose fixed $L^k$ norms are $O(\nu^{-1})$.
The moment estimate applies to both rotations;
compatibility cancels probe mean shifts in the second
to first order. Since it shifts $q$ by $F_a$,
Eq.~\eqref{eq:disturbance}
gives $U_a^\dagger qU_a=F_a+O_2(1/(\nu\sqrt N))$ and
$U_a^\dagger F_jU_a=F_j+O_2(1/(\nu\sqrt N))$ for $j\ne a$.
Diagonalize $Q$ by parameter rotation. For each
eigenvalue $\lambda_a>0$, take $A=B_a/\lambda_a$, $\nu=1$.
Successive pairs preserve earlier readouts and add
$O_2(N^{-1/2})$ errors. Measure the remaining directions
in $\mathcal C_\rho$ jointly if commuting, or via
$e^{-iF_jp/\epsilon}$ with readouts $\epsilon q$,
$\epsilon=N^{-1/4}$; their $\beta_{X_j}=0$ gives
$O_2(\epsilon)$ disturbances. If all $X_j$ commute,
their joint measurement attains $C_H$.

For $r\leq\epsilon$, compatibility and $\beta_{W_2}=O(r)$
give $O_2((\epsilon^{-1}+r\epsilon^{-2})/\sqrt N)
=O_2(\epsilon)$ readout errors.
For $r\geq\epsilon$, $\omega(W_j,A)/r\to\langle v_j,A\rangle_0$
on $[A,\rho_0]=0$. Since $L>0$, the largest singular
value stays positive, giving bounded $A$ by rotation
with $\nu=r$, $\beta_A=O(r)$; hence $O_2(1/(r\sqrt N))$.
Raw readouts $\widetilde T_j$ with error
$w^2=\sum_j\|(\widetilde T_jV-VF_j)P\|_2^2$
have normalized response $I_m+O(w)$ by Cauchy--Schwarz.
Centering and subtracting response errors project off
identity and SLD fluctuations in the real Hilbert--Schmidt
inner product. Inverting the response gives local
unbiasedness with squared error at most $(1+O(w))w^2$.

\textit{Appendix B: Variational limit.---}
Set $U_{\bm p}=e^{-i\sum_jp_jF_j/\epsilon}$,
$\bm Z=(F_{A_1},\ldots,F_{A_s})$, $r/\epsilon\to t$.
On compact momentum sets, single-probe rotations give
$U_{\bm p}^\dagger\bm ZU_{\bm p}=\bm Z-tM\bm p+o_2(1)$.
Duhamel expansion gives
\begin{equation}
\begin{aligned}
B_{j,N}
&=(i\epsilon U_{\bm p}^\dagger\partial_{p_j}U_{\bm p}
-F_j)/\epsilon\\
&=\sum_kp_k\int_0^1(1-x)
U_{x\bm p}^\dagger F_{K_{jk}}U_{x\bm p}\,dx
\ \longrightarrow b_j .
\end{aligned}
\label{eq:AB}
\end{equation}
For smooth Fourier tests $a$, $[F_j,a(\bm Z)]/\epsilon\to
it\,d_ja$ in weighted moments.
Append a normalized orthogonal packet $e_0$; approximate
$(\pi/2)(|\psi\rangle\langle e_0|-|e_0\rangle\langle\psi|)$
by finite momentum modes and Fourier functions.
Replacing Fourier factors by probe unitaries and pairing
adjoints gives the anti-Hermitian approximant $G_N$.
Applying $e^{G_N}$ to $e_0$ gives exact isometries $\psi_N$.
Then
$\|[F_j,G_N^n]P/\epsilon\|_2\leq C^n(1+n)^2$
by product rotations of angle $O(n/\sqrt N)$.
Termwise Gaussian convergence, including derivatives,
gives the upper bound: the rescaled errors of the
positions after $U_{\bm p}\psi_N$ are
$i\partial_{p_j}\psi_N+B_{j,N}\psi_N+[F_j,\psi_N]/\epsilon$,
followed by calibration.

For the converse, coarse graining and calibration
permit finite-outcome measurements. Expansion gives
\begin{align}
\sum_j\|\mathcal Q_j(VP)\|_2^2
={}&R-C_H+\sum_j\|[F_j,P]\|_2^2\nonumber\\
&+\sum_j\Tr(h_j[[F_j,P],P]).
\label{eq:Aexact}
\end{align}
The insertion $[[W_j,S],S]S^{-1}$ is orthogonal to $S$
and $O(r^2)$ since $[B,\rho_0]=0$.
Hence $\|[[F_j,P],P]P^{-1}\|_2=O(r^2)$,
$\sum_j\|[F_j,P]\|_2^2=r^2L/4+O(r^3)$, and for
near-optimal $\|h_jP\|_2=O(\epsilon)$,
$E_N=\epsilon^{-2}\sum_j\|\mathcal Q_j(VP)\|_2^2
=(R-C_H)/\epsilon^2+t^2L/4+o(1)$.
Set $X=e^{-i\sum_jp_jT_j/\epsilon}VP U_{\bm p}^\dagger$,
$C_j=U_{\bm p}B_{j,N}U_{\bm p}^\dagger$.
Then $i\partial_{p_j}X+XC_j=
e^{-i\bm p\cdot\bm T/\epsilon}\mathcal Q_j(VP)
U_{\bm p}^\dagger/\epsilon$.
Let $M_{\bm x}=\prod_a g_\lambda(Z_a-x_a)$ in fixed order,
where $g_\lambda^2$ is the centered Gaussian density of
variance $\lambda^2$. Set $h_N=\|XM_{\bm x}\|_2$ and
$\eta_N=XM_{\bm x}/h_N$.
Successive integration gives
$\int M_{\bm x}M_{\bm x}^\dagger d\bm x=I$;
$X^\dagger X=U_{\bm p}\rho_NU_{\bm p}^\dagger$.
Fix $\lambda>0$, $|\bm p|\leq\Lambda$. Ordered modes of
total signed frequency $\bm\xi$ have rotated single-probe trace
$1+(-it\bm\xi\cdot M\bm p-|\bm\xi|^2/2+o(1))/N$,
including first momentum derivatives. The traceless
density derivative is $O(\epsilon r)$; subtracting the
identity from the mode product bounds the derivative
of its $N$th power by $C_\Lambda$ times the sum of
absolute frequencies. Fourier integration gives
$h_N^2\to\phi_v(\bm x+tM\bm p)$ locally in $C^1_{\bm p}$,
where $\phi_v$ is Gaussian of covariance $vI$,
$v=1+\lambda^2$.
Plancherel on $X(Z_a-x_a)M_{\bm x}$ differentiates
Gaussian factors (norm $\lambda$) and the ordered
product $W(\bm k)=\prod_a e^{ik_aZ_a}$, giving
$X(Z_a-W_{<a}Z_aW_{<a}^\dagger)W(\bm k)$ for prefix
$W_{<a}$. These rotations preserve $\rho_0$, with
centered and mean changes $O(|\bm k|/\sqrt N)$ and
$O(r|\bm k|)$. Hence in Hilbert--Schmidt $L^2_{\bm x}$,
$\|X(Z_a-x_a)M_{\bm x}\|\leq
\lambda+C_{\lambda,\Lambda}(r+N^{-1/2})$.
By Eq.~\eqref{eq:AB}, $C_j=b_j(\bm p,\bm Z+tM\bm p)+o(1)$
in $\|X(\cdot)\|_2$. Linearity gives
$\|X[C_j-b_j(\bm p,\bm x+tM\bm p)]M_{\bm x}\|_{L^2_{\bm x}}
=O_\Lambda(\lambda)+o(1)$.
Weight by $f_\Lambda^2$ for real normalized smooth
$f_\Lambda=\Lambda^{-m/2}f(\bm p/\Lambda)$ supported on
$|\bm p|\leq\Lambda$; energy is at most
$E_N+O_\Lambda(\lambda)+o(1)$.
Since $\Re\langle\eta_N,\partial_{p_j}\eta_N\rangle=0$,
the derivative energy of $h_N$ separates, with lower
limit $t^2L/(4v)$ by Fatou's lemma.
Under $\bm z=\bm x+tM\bm p$, differentiation becomes
$D_j$ and $f_\Lambda\eta_N(\bm p,\bm z-tM\bm p)$ is
normalized at each $\bm z$.
On compact $\bm z$ sets use density convergence and
$\phi_1\leq v^{s/2}\phi_v$, extending by an orthogonal
constant packet with a smooth cutoff at vanishing
Gaussian-tail cost. The packet derivative costs
$O(\Lambda^{-2})$. Removing the cutoff after $N\to\infty$
gives $\mathcal F(t)\leq v^{s/2}[\liminf_NE_N+
O_\Lambda(\lambda)-t^2L/(4v)]+O(\Lambda^{-2})$;
take $\lambda\to0$, then $\Lambda\to\infty$.

\textit{Appendix C: Limiting coefficients.---}
Set $a_j=\Re\int\psi^\dagger\mathcal D_j\psi\,d\bm p$,
$(\mathrm{curl}_d\bm a)_{jk}=d_ja_k-d_ka_j$.
Integration by parts gives
$Y_{jk}+t(\mathrm{curl}_d\bm a)_{jk}
=-2\Im\int(\mathcal D_j\psi)^\dagger\mathcal D_k\psi\,d\bm p$.
Positivity of the Gram matrix of $\mathcal D_j\psi-a_j\psi$
implies
\begin{equation}
\mathcal F(t)\geq\inf_{\bm a}\EE
\left[|\bm a|^2+\tfrac12\Tr|Y+t\,\mathrm{curl}_d\bm a|\right].
\label{eq:Acurl}
\end{equation}
Project onto $\ker M$ for the residual lower bound.
Jacobi gives $d_iY_{jk}+d_jY_{ki}+d_kY_{ij}=0$;
hence $d_i(\Pi Y\Pi)=0$. Integration in active coordinates
gives a quadratic $\bm a$ with
$\mathrm{curl}_d\bm a=-(Y-\Pi Y\Pi)$.
A phase change gives potential $\bm a/t+\Pi Y\Pi\,\bm p/2$.
Gaussian magnetic ground states and broad packets
in the other directions approach energy
$\EE\Tr|\Pi Y\Pi|/2+\EE|\bm a|^2/t^2$.
If $\Pi Y\Pi=0$, the upper bound is $\kappa/t^2$.
Equation~\eqref{eq:Acurl} bounds $t\bm a$ in Gaussian
$L^2$ and forces $Y+\mathrm{curl}_d(t\bm a)\to0$ in $L^1$
for near-minimizers. Weak lower semicontinuity proves
the reverse limiting bound. Differentiation lowers
Hermite degree by one, restricting the minimum to
centered quadratics. For two parameters the map
$T\bm a=d_1a_2-d_2a_1$ obeys
$TT^\dagger=L I+\sum_j\bm u_j\bm u_j^T$
on linear functions, with adjoint taken in Gaussian
$L^2$; inversion gives $\kappa$.

For two parameters with $c_j=0$, set $Z=Y_{12}$;
$d_jZ=0$. Multiply the current identity by $s(Z)$,
$|s|\leq1$, and integrate by parts for Eq.~\eqref{eq:scalar}.
With $a_1=ts(Z)\bm u_2\cdot\bm z/2$,
$a_2=-ts(Z)\bm u_1\cdot\bm z/2$, the residual field is
$Z-t^2Ls(Z)/2$. The Gaussian construction attains
$t^2L\EE s^2/4+\EE|Z-t^2Ls/2|$.
Minimizing over $s$ gives Eq.~\eqref{eq:crossover}.

\textit{Appendix D: Spin ensembles.---}
Use Appendix A's noise inequality with SLD cost $2$,
$M_z=\sum_k\sigma_z^{(k)}$, and a nondecreasing
function $s:\mathbb R\to[-1,1]$.
For an up-to-down flip $a\to b$, set $A=P_a+P_b$,
$D=P_as(M_a)-P_bs(M_b)$, with probabilities $P_a,P_b$
and magnetizations $M_a,M_b$.
With preparation sign $\chi_k=+1$ for upward and
$\chi_k=-1$ for downward polarization, set
$x=\chi_k\Re(h_1)_{ab}$, $y=\chi_k\Im(h_2)_{ab}$.
The quadratic $A(x^2+y^2)-2Dxy+2D(x-y)/\sqrt N$
has minimum $-2D^2/[N(A+D)]$.
Other entries have nonnegative cost.
With up-spin probabilities $p_k=(1+\chi_k r)/2$,
$M_{\ne k}=M_z-\sigma_z^{(k)}$, and
$d_k=p_ks(M_{\ne k}+1)-(1-p_k)s(M_{\ne k}-1)$,
summing flips gives
\begin{equation}
R_N-2\geq\frac2N\left[
\EE[M_zs(M_z)]-\sum_k\EE\frac{d_k^2}{1+d_k}\right].
\label{eq:A_finite}
\end{equation}
For cutoff $l>0$, set $s(M_z)=\max[-1,\min(1,M_z/l)]$.
For antiparallel spins $R_N-2=\Delta_N^{\anti}$;
Fig.~\ref{fig:crossover}(b) uses $l=2r^2N$ and binomial
convolutions. For parallel spins choose $l=N^{1/3}$,
giving $d_k\geq-r$, $|d_k|\leq r+N^{-1/3}$, and
$0\leq|M_z|-M_zs(M_z)\leq N^{1/3}/4$.
At $r=h/\sqrt N$, Eq.~\eqref{eq:A_finite} yields
$R_N^{\para}-2\geq2\EE|M_z|/N-O_h(N^{-2/3})$.
Reference~\cite{Chen2026}, Eqs.~(S99) and (S111), supplies
the matching upper bound (an odd last spin costs
$O(N^{-1})$). The central limit theorem, bounded second
moments, and subtraction of $2r$ give the first line
of Eq.~\eqref{eq:spins}.

\textit{Appendix E: Classical feedback.---}
For conditional per-probe Fisher matrix $F\leq J$, set
$\ell=\Tr[J^{-1}(J-F)J^{-1}]$.
Diagonalizing $J^{-1/2}FJ^{-1/2}$ gives
$\ell\leq\Tr(F^{-1}-J^{-1})\leq\ell/(1-\|J\|\ell)$
when $\|J\|\ell<1$ ($\|\cdot\|$ is the operator norm).
Hence $\ell\geq\Delta_k/(1+\|J\|\Delta_k)$ for each
$k$-probe block, including singular $F$ by continuity.
By the Fisher information chain rule and affineness of $\ell$,
\begin{equation}
\min_{k\leq n}\frac{\Delta_k}{1+\|J\|\Delta_k}
\leq\Delta_{\leq n}\leq\min_{k\leq n}\Delta_k .
\label{eq:Afeedback}
\end{equation}
Theorem~1 and Eq.~\eqref{eq:lower} give
$\Delta_{\leq n}=\Theta(n^{-\gamma})$ if
$\Delta_N=\Theta(N^{-\gamma})$, hence
$m_\delta=\Theta(\delta^{-1/\gamma})$.
In the crossover with $n$ pairs, Eq.~\eqref{eq:lower}
excludes $k/n\to0$. For $u=2r^2\sqrt{2n}/g\to u_0$
and $k/n\to x>0$, $\sqrt{2n}\Delta_k\to
2g x^{-1/2}H(u_0\sqrt x)$, minimized at $x=1$.
Equation~\eqref{eq:Afeedback} gives Eq.~\eqref{eq:resource}.

\end{document}